\documentclass[11pt,a4paper,reqno]{amsart}

\usepackage[margin=29mm,bottom=28mm]{geometry}
\usepackage{amssymb}
\usepackage[hidelinks]{hyperref}

\newtheorem{theorem}{Theorem}[section]
\newtheorem{lemma}[theorem]{Lemma}
\newtheorem{proposition}[theorem]{Proposition}
\newtheorem{corollary}[theorem]{Corollary}
\theoremstyle{remark}

\numberwithin{equation}{section}

\DeclareMathOperator{\diag}{diag}
\DeclareMathOperator{\rank}{rank}

\newcommand{\R}{\mathbb R}
\newcommand{\C}{\mathbb C}
\newcommand{\dd}{\,\mathrm d}
\newcommand{\Dmax}{D(L_0^*)}
\newcommand{\Dmin}{D(L_0)}
\newcommand{\Ncal}{\mathcal N}
\newcommand{\Schatten}{\mathfrak S}

\allowdisplaybreaks[1]
\title[Distribution of eigenvalues on the half-line]{Distribution of
eigenvalues of an even-order differential operator with rapidly
oscillating coefficients on the half-line}
\author[I. Kh. Khusnullin]{Ilfat Kh. Khusnullin}
\address[Ilfat Kh. Khusnullin]{Akmulla Bashkir State Pedagogical University,
Ufa, Russia}
\email{khusnullinikh@mail.ru}
\author[Ya. T. Sultanaev]{Yaudat T. Sultanaev}
\address[Yaudat T. Sultanaev]{Center for Fundamental and Applied Mathematics,
Lomonosov Moscow State University, Moscow, Russia}
\address[Yaudat T. Sultanaev]{Akmulla Bashkir State Pedagogical University,
Ufa, Russia}
\email{sultanaevyt@gmail.com}
\author[N. F. Valeev]{Nurmukhamet F. Valeev}
\address[Nurmukhamet F. Valeev]{Institute of Mathematics with Computing
Centre, Ufa Federal Research Centre of the Russian Academy of Sciences,
Ufa, Russia}
\email{valeevnf@yandex.ru}
\hypersetup{
  pdftitle={Distribution of eigenvalues of an even-order differential
    operator with rapidly oscillating coefficients on the half-line},
  pdfauthor={Ilfat Kh. Khusnullin, Yaudat T. Sultanaev, Nurmukhamet F. Valeev}
}

\begin{document}

\begin{abstract}
We consider a class of non-semibounded singular differential operators
of order \(2n\) on the positive half-line. The potential is of the form
\(q_1=q+h\), where \(q\) is regularly varying with index
\(\alpha>2n/(2n-1)\) and \(h\) is a rapidly oscillating function whose
amplitude may be of order \(q\). We obtain asymptotic formulas for a
fundamental system of solutions at infinity and determine the defect
indices of the minimal operator. Every self-adjoint extension has
compact resolvent. Its eigenvalue distribution function has asymptotic
formulas at \(+\infty\) and \(-\infty\) expressed in terms of \(q\).
For the power model \(q(x)=x^\alpha\) with oscillating phase \(x^\beta\),
the formulas hold under the condition \(\beta>1+\alpha/(2n)\).
\end{abstract}
\maketitle

\section{Introduction}

Let \(L_0\) be the minimal differential operator generated in
\(L_2(0,+\infty)\) by the differential expression
\begin{equation}\label{eq:expression}
 \ell y:=(-1)^n y^{(2n)}-q_1(x)y,\qquad
 q_1(x)=q(x)+h(x),\qquad n\ge1,\quad x>0.
\end{equation}
Here \(q\) is the regular part of the potential. For sufficiently large
\(x\), \(h(x)=a(x)S(\varphi(x))\), where \(S\) is periodic. The amplitude
\(a(x)\) may be of the same order as \(q(x)\), so \(q_1\) may change sign
arbitrarily far out on the half-line. We study the asymptotic behavior
of the eigenvalue distribution function \(N_L(\lambda)\) of a
self-adjoint extension \(L\) of \(L_0\) as \(\lambda\to\pm\infty\).

The classical spectral theory of non-semibounded ordinary differential
operators with regular growth is developed in the monograph of
Kostyuchenko and Sargsyan \cite{KostyuchenkoSargsyan}. For the
Sturm--Liouville expression on a half-line, Murtazin and Sultanaev
\cite{MurtazinSultanaev} treated oscillating perturbations and obtained
asymptotics for the distribution of eigenvalues. Asymptotic integration
for higher-order equations with nonregular coefficients was studied in
\cite{ValeevNazirovaSultanaev,ValeevMyakinovaSultanaev}. In
\cite{KhusnullinSultanaevValeev}, we obtained formulas for the
eigenvalue distribution function on the whole line and determined the
defect indices on each half-axis under the hypotheses of that paper.
The leading term there is expressed in terms of \(q\)
\cite[formula (4.10)]{KhusnullinSultanaevValeev}.

On a half-line the regular endpoint and the singular endpoint both
enter the domain of the operator. In the case studied below the
minimal operator has defect indices \((n+1,n+1)\). A separated
self-adjoint problem requires \(n\) conditions at zero and one additional
condition at infinity. We give the boundary form explicitly and obtain
the same leading counting terms for every self-adjoint extension,
including extensions with coupled endpoint conditions.

We first obtain asymptotic formulas for a fundamental system of
solutions of \(\ell y=\lambda y\) as \(x\to+\infty\) for each fixed
\(\lambda\). We apply the Floquet transformation to the system in
the fast variable. The two characteristic roots issuing from
\(\pm i\) remain on the imaginary axis. The asymptotic formulas identify
the boundary data at \(+\infty\) and give a bound for the Green kernel
that is uniform on the tail.
On the finite interval we use an estimate for the primitive of \(h\)
and the variational principle. These two estimates give the
asymptotics of \(N_L(\lambda)\).

The resulting spectral scale is \(a_R R^{1/(2n)}\), where \(q(a_R)=R\).
For \(q(x)=x^\alpha\) and \(\varphi(x)=x^\beta\), our assumptions on
the phase hold when \(\beta>1+\alpha/(2n)\).

\section{Statement of the problem and main results}

Put \(m=2n\), \(\kappa=1/m\), and \(p=1-\kappa\).
Assume that \(q\) and \(h\) are real and locally bounded on
\([0,\infty)\), and that \(q>0\).
The hypotheses below concern \(x\ge x_0>0\).

\begin{enumerate}
\item[(Q)] The function \(q\) is \(C^2\) and strictly increasing on
\([x_0,\infty)\). It is regularly varying at infinity with index
\(\alpha>1/p\), in the sense that \(q(tx)/q(x)\to t^\alpha\) for each
\(t>0\). Its derivatives satisfy
\begin{equation}\label{eq:q-derivatives}
 |q^{(j)}(x)|\le C_j x^{-j}q(x),\qquad j=1,2.
\end{equation}

\item[(H)] There are a real continuous \(T\)-periodic function \(S\)
with zero mean, a real locally absolutely continuous function \(b\)
with \(b'\in L_1(x_0,\infty)\), and a real \(C^2\) phase \(\varphi\)
with \(\varphi'>0\), such that
\begin{equation}\label{eq:h}
 h(x)=a(x)S(\varphi(x)),\qquad a(x)=q(x)b(x).
\end{equation}
Writing
\begin{equation}\label{eq:phase-ratio}
 \mu(x)=q(x)^{1/(2n)},\qquad
 \chi(x)=\frac{\mu(x)}{\varphi'(x)},
\end{equation}
we require \(\chi(x)\to0\) and \(\chi'\in L_1(x_0,\infty)\).
\end{enumerate}

The function \(b\) is bounded by the assumption on \(b'\). The condition
on \(\chi\) expresses a scale separation and gives finite variation of
the corresponding small parameter. For example, it holds if \(\chi\)
is eventually decreasing to zero. A constant amplitude and the
profile \(S(t)=\sin t\) give the model \(h=bq\sin\varphi\).

The operator \(L_0\) is the closure in \(L_2(0,+\infty)\) of the
restriction of \(\ell\) to \(C_c^\infty(0,+\infty)\). Its adjoint
\(L_0^*\) acts by \(\ell\) on the domain
\[
 \Dmax=\{y\in L_2(0,\infty):
  y,\ldots,y^{(m-1)}\in AC_{\mathrm{loc}}([0,\infty)),\
  \ell y\in L_2(0,\infty)\}.
\]
At zero the traces are understood from the right. The domain
description follows by testing the adjoint against compactly
supported smooth functions and integrating the distributional
identity for \(y^{(m)}\) on bounded intervals. For large \(R\)
let \(a_R=q^{-1}(R)\) be
the inverse of the increasing tail of \(q\), and set
\begin{equation}\label{eq:scale}
 W(R)=a_R R^\kappa,\qquad d=\kappa+\frac{1}{\alpha}.
\end{equation}
For an operator \(L\) with discrete spectrum, let \(\Ncal_L(I)\) be
the number of its eigenvalues in \(I\), counted with multiplicities.
The eigenvalue distribution function is defined by
\begin{equation}\label{eq:N}
 N_L(\lambda)=
 \begin{cases}
  \Ncal_L((0,\lambda]),& \lambda>0,\\
  0,& \lambda=0,\\
  -\Ncal_L([\lambda,0)),&\lambda<0.
 \end{cases}
\end{equation}
We also write
\[
 N_L^+(R)=\Ncal_L((0,R]),\qquad N_L^-(R)=\Ncal_L([-R,0)).
\]

\begin{theorem}\label{th:main}
Suppose \emph{(Q)} and \emph{(H)} hold. Then the defect indices of
\(L_0\) are \((n+1,n+1)\). Every self-adjoint extension \(L\)
of \(L_0\) has compact resolvent and
\begin{equation}\label{eq:phase-integrals}
 N_L(\lambda)\sim\delta(\lambda)\qquad(\lambda\to\pm\infty),
 \qquad
 \delta(\lambda)=\frac1\pi\int_0^{+\infty}
    \bigl[(q(x)+\lambda)_+^{1/(2n)}-q(x)^{1/(2n)}\bigr]\dd x,
\end{equation}
where \(s_+=\max(s,0)\). More explicitly,
\begin{equation}\label{eq:weyl}
 N_L^+(R)\sim C_+ W(R),\qquad
 N_L^-(R)\sim C_- W(R)\qquad (R\to\infty),
\end{equation}
where
\begin{equation}\label{eq:constants}
 \begin{split}
 C_+&=\frac{1}{\pi}\int_0^\infty
        \bigl[(t^\alpha+1)^\kappa-t^{\alpha\kappa}\bigr]\dd t,\\
 C_-&=\frac{1}{\pi}\int_0^\infty
        \bigl[t^{\alpha\kappa}-(t^\alpha-1)_+^\kappa\bigr]\dd t .
 \end{split}
\end{equation}
In particular, the positive and negative eigenvalues form two
sequences tending to \(+\infty\) and \(-\infty\), respectively.
\end{theorem}

The integrals in \eqref{eq:constants} converge because their
integrands are \(O(t^{-\alpha p})\) at infinity.
The integral in \eqref{eq:phase-integrals} is the half-line analogue
of \cite[formula (4.10)]{KhusnullinSultanaevValeev}. For example, at
fixed \(x\), the momenta
with energy \(\xi^m-q(x)\) in \((0,R]\) have total length
\(2[(q(x)+R)^\kappa-q(x)^\kappa]\). The factor \(1/(2\pi)\)
for one-dimensional phase space gives the formula for positive \(\lambda\).

\begin{theorem}\label{th:tail}
Under \emph{(Q)} and \emph{(H)}, let \(L_{X,\infty}\) be any self-adjoint
realization of \eqref{eq:expression} on \((X,\infty)\). There are
\(X_1\ge x_0\) and \(C>0\), independent of \(X\ge X_1\), \(R\ge1\),
and the choice of realization, such that
\begin{equation}\label{eq:tail-count}
 \Ncal_{L_{X,\infty}}([-R,R])
       \le C\left(1+R\int_X^\infty q(x)^{-p}\dd x\right).
\end{equation}
For any two self-adjoint extensions of \(L_0\), the difference
between their counting functions on bounded intervals is uniformly
bounded over the intervals.
\end{theorem}

\section{Asymptotic formulas for a fundamental system of solutions}

Consider the equation \(\ell y=\lambda y\), where \(\lambda\in\C\) is
fixed. Put \(\sigma=(-1)^n\) and
\(Y=(y,y',\ldots,y^{(m-1)})^{\mathsf T}\), and index the derivative
coordinates by \(0,\ldots,m-1\). Let \(B_0\) be the companion matrix
with ones on the superdiagonal and entry \(\sigma\) in the lower left
corner, and let \(B_1\) have only the entry \(\sigma\) in that corner.
Then the equation takes the form
\begin{equation}\label{eq:first-system}
 \begin{gathered}
 Y'=(A_0(x,\lambda)+A_1(x))Y,\\
 A_0(x,\lambda)=B_0-B_1+(q(x)+\lambda)B_1,\qquad
 A_1(x)=h(x)B_1 .
 \end{gathered}
\end{equation}
Set
\[
 D(\mu)=\diag(1,\mu,\ldots,\mu^{m-1}),\qquad
 G=\diag(2j-m+1)_{j=0}^{m-1}.
\]
We use the functions
\[
 \omega(x)=\frac{\mu'(x)}{2\mu(x)}=\frac{q'(x)}{4nq(x)},
 \qquad r(x)=\frac{\omega(x)}{\mu(x)} .
\]
The substitution
\begin{equation}\label{eq:scaling}
 Y=\mu^{-(m-1)/2} D(\mu)U
\end{equation}
in \eqref{eq:first-system} gives
\begin{equation}\label{eq:normalised-system}
 U'=\mu\bigl(B_0-rG+bS(\varphi)B_1\bigr)U+\lambda q^{-p}B_1U .
\end{equation}
Indeed, \(\mu^m=q\), and the logarithmic derivative of the matrix
in \eqref{eq:scaling} is \(\omega G\).
By \eqref{eq:q-derivatives}, \(r=O((x\mu)^{-1})\) and
\(r'=O((x^2 \mu)^{-1})\). Thus \(r\to0\) and \(r'\in L_1\).

Define the real skew-symmetric, invertible matrix \(J\) by
\begin{equation}\label{eq:J}
 J_{j\ell}=\sigma(-1)^\ell {\bf 1}_{j+\ell=m-1}
            \qquad (0\le j,\ell<m).
\end{equation}
A matrix \(D\) is Hamiltonian relative to \(J\) if
\(D^{\mathsf T}J+JD=0\). The companion matrix for the equation
\(\sigma y^{(m)}=c y\) is Hamiltonian, as follows from the
bilinear Lagrange identity. Taking \(c=1\) and varying \(c\)
shows that \(B_0\) and \(B_1\) are Hamiltonian.
The opposite entries of \(G\) sum to zero, so \(G\) also has
this property. The scalar factor in \eqref{eq:scaling} gives
\[
 \bigl(\mu^{-(m-1)/2}D(\mu)\bigr)^{\mathsf T}
 J\bigl(\mu^{-(m-1)/2}D(\mu)\bigr)=J.
\]

\subsection{The periodic system with fixed parameters}

We use the Floquet factorization for periodic systems
\cite{CoddingtonLevinson}. For fixed real \(\zeta=(\chi,b,r)\),
consider the system in the fast variable \(s\)
\begin{equation}\label{eq:cell}
 \partial_s M(s;\zeta)
   =\chi\bigl(B_0-rG+bS(s)B_1\bigr)M(s;\zeta),\qquad M(0;\zeta)=I .
\end{equation}
We use parameters with \(b\) in a bounded interval and
\(|\chi|,|r|\) sufficiently small.

\begin{lemma}\label{lem:floquet}
There is a real Hamiltonian matrix \(F(\zeta)\) and a real
\(T\)-periodic matrix \(P(s;\zeta)\) with \(P^{\mathsf T}JP=J\)
such that
\begin{equation}\label{eq:floquet}
 M(s;\zeta)=P(s;\zeta)\exp(\chi sF(\zeta)),
 \qquad F(0,b,r)=B_0-rG.
\end{equation}
Uniformly in \(s\), \(P=I+O(\chi)\) and
\(F=B_0-rG+O(\chi)\). The matrices \(F,P\) have bounded
first parameter derivatives on smaller parameter sets.
\end{lemma}

\begin{proof}
The Volterra series for \eqref{eq:cell} is analytic in the parameters.
On a period it gives
\[
 M(T;\zeta)=I+T\chi(B_0-rG)+O(\chi^2)
\]
because \(S\) has zero mean. The logarithm given by the power series
at \(I\) is available uniformly for small \(|\chi|\).
Thus \(F=(T\chi)^{-1}\log M(T;\zeta)\) extends analytically
to \(\chi=0\) with the stated value. Since \(M^{\mathsf T}JM=J\),
we have \(J^{-1}M(T;\zeta)^{\mathsf T}J=M(T;\zeta)^{-1}\). Applying
the logarithm gives \(F^{\mathsf T}J+JF=0\).
Define \(P(s;\zeta)=M(s;\zeta)e^{-\chi sF(\zeta)}\).
Periodicity of the coefficient gives \(M(s+T;\zeta)=M(s;\zeta)M(T;\zeta)\),
hence \(P(s+T;\zeta)=P(s;\zeta)\). Both factors in \(P\) preserve \(J\).
The estimates and bounded derivatives on \([0,T]\) follow from
analyticity and \(P(s;0,b,r)=I\), and extend to all \(s\) by periodicity.
\end{proof}

The eigenvalues of \(B_0\) are the distinct roots
\(\varepsilon_j\), \(1\le j\le m\), of \(\varepsilon^m=\sigma\).
We use the enumeration in \cite[formula (3.2)]{KhusnullinSultanaevValeev}.
\begin{equation}\label{eq:root-order}
 \varepsilon_1=i,\qquad \varepsilon_{n+1}=-i,\qquad
 \operatorname{Re}\varepsilon_j<0,\quad
 \varepsilon_{j+n}=-\varepsilon_j\qquad (2\le j\le n).
\end{equation}
For \(F\) close to \(B_0\) let \(\rho_j(\zeta)\) denote the simple
eigenvalue near \(\varepsilon_j\). We use the eigenvector matrix
\(V(\zeta)\) whose \(j\)-th column is the spectral projection of
\(F(\zeta)\) near \(\varepsilon_j\) applied to
\((1,\varepsilon_j,\ldots,\varepsilon_j^{m-1})^{\mathsf T}\).
The contours can be chosen as fixed small circles around the roots.
Consequently \(V,V^{-1}\) and their first parameter derivatives
are bounded, and
\begin{equation}\label{eq:F-spectrum}
 F V=V\diag(\rho_j),\qquad
 V(\zeta)\longrightarrow T_0=(\varepsilon_j^\ell)_{\ell,j}
       \quad\text{as }|\chi|+|r|\longrightarrow0.
\end{equation}
These limits hold uniformly for bounded \(b\).

For real parameters the spectrum of \(F\) is invariant under
\(\rho\mapsto\bar\rho\) and \(\rho\mapsto-\rho\). The second
invariance follows from \(J^{-1}F^{\mathsf T}J=-F\).
The eigenvalue near \(i\) is fixed by \(\rho\mapsto-\bar\rho\),
and is therefore purely imaginary. The eigenvalue near \(-i\)
is its conjugate. Roots near eigenvalues of \(B_0\) with positive
or negative real part retain the respective signs. Each group of
roots of \(B_0\) having the same real part is a singleton or a
conjugate pair. The corresponding \(\rho_j\) have equal real parts
within each such group. The real parts of distinct groups remain
separated by a positive constant on a sufficiently remote tail.

\subsection{Asymptotic integration}

The following elementary power bounds are a consequence of regular
variation \cite{BinghamGoldieTeugels}.
Fix \(0<\epsilon<\alpha-1/p\). By the limit
at the dilation \(2\) and eventual monotonicity,
\begin{equation}\label{eq:power-lower}
 \frac{q(Xt)}{q(X)}\ge c_\epsilon t^{\alpha-\epsilon}
       \qquad (t\ge1,\ X\ge X_1).
\end{equation}
To see this, iterate \(q(2u)/q(u)\ge2^{\alpha-\epsilon}\) and
use monotonicity between consecutive powers of \(2\).
In particular \(q^{-p}\in L_1(X_1,\infty)\).
The same argument with the upper bound
\(q(2u)/q(u)\le 2^{\alpha+\epsilon}\) yields
\(q(X)=X^{\alpha+o(1)}\).

\begin{proposition}\label{prop:fundamental}
For each fixed \(\lambda\in\C\) the equation \(\ell y=\lambda y\) has a
fundamental system of solutions \(y_j(x,\lambda)\), \(j=1,\ldots,m\).
Put \(Y_j=(y_j,y'_j,\ldots,y_j^{(m-1)})^{\mathsf T}\) and
\(\mu_j(x)=\mu(x)\rho_j(\zeta(x))\), where
\(\zeta(x)=(\chi(x),b(x),r(x))\). Then, as \(x\to+\infty\),
\begin{equation}\label{eq:fundamental}
 \begin{gathered}
 Y_j(x,\lambda)=q(x)^{-p/2}e^{\Phi_j(x)}D(\mu(x))
  \bigl((1,\varepsilon_j,\ldots,\varepsilon_j^{m-1})^{\mathsf T}
           +o(1)\bigr),\\
 \Phi_j(x)=\int_{X_1}^x \mu_j(t)\dd t .
 \end{gathered}
\end{equation}
The functions \(\Phi_j\) can be chosen independently of \(\lambda\).
The functions \(\mu_1,\mu_{n+1}\) are purely imaginary. For all other
indices the sign of \(\operatorname{Re}\mu_j(x)\) for sufficiently large
\(x\) is the same as the sign of \(\operatorname{Re}\varepsilon_j\).
\end{proposition}

\begin{proof}
Use \(U=P(\varphi(x);\zeta(x))V(\zeta(x))u\) in
\eqref{eq:normalised-system}. For fixed \(\zeta\),
\eqref{eq:floquet} gives
\[
 P_s=\chi\bigl(B_0-rG+bS(s)B_1\bigr)P-\chi P F .
\]
Since \(\varphi'\chi=\mu\), the fast derivative produces the term
\(\mu F\) in the transformed system. All other terms are bounded in
norm by a constant times
\[
 |\lambda|q^{-p}+|\chi'|+|b'|+|r'| .
\]
They arise from the \(\lambda\)-term in \eqref{eq:normalised-system} and
from the parameter derivatives of \(P\) and \(V\). The bound is
integrable, so
\begin{equation}\label{eq:diagonal-system}
 u'=\diag(\mu_j(x))u+E_\lambda(x)u,\qquad E_\lambda\in L_1(X_1,\infty).
\end{equation}

For the \(j\)-th column put \(u=e^{\Phi_j}v\). In the equation
for \(v_\ell\) use the kernel
\[
 \exp\!\left(\int_t^x
          (\mu_\ell(s)-\mu_j(s))\dd s\right).
\]
For a group with smaller real part integrate from the start of
a sufficiently remote tail to \(x\). For the equal or larger
groups integrate from infinity to \(x\), adding the constant
coordinate \((e_j)_\ell\). The kernels have modulus at most one
in the indicated directions. The resulting operator on bounded
continuous vectors has norm at most a fixed multiple of the
\(L_1\)-norm of \(E_\lambda\) on the chosen tail and is a contraction
there. The integrals from infinity tend to zero. In the integrals
from a finite point the kernel tends to zero for fixed \(t\),
because the real parts of the two groups are separated and
\(\int^\infty \mu=\infty\). Dominated convergence now gives
\(v(x)=e_j+o(1)\). Removing the respective scalar exponentials
gives a matrix tending to the identity, so the columns are
independent. Multiplying back by \(P,V\) and
\eqref{eq:scaling} gives \eqref{eq:fundamental}.
\end{proof}

\section{Defect indices of the minimal operator and boundary conditions}

The roots of \(\varepsilon^m=(-1)^n\) include \(i\) and \(-i\).
There are \(n-1\) roots with strictly negative real part and
\(n-1\) with strictly positive real part. Formula
\eqref{eq:fundamental} bounds the modulus of each of the
central solutions by \(Cq^{-p/2}\). These two solutions and
the \(n-1\) decreasing solutions are in \(L_2\) on the tail.

\begin{lemma}\label{lem:l2dimension}
For every fixed \(\lambda\in\C\), the space of solutions of
\(\ell y=\lambda y\) that lie in \(L_2\) on the tail has dimension \(n+1\).
\end{lemma}

\begin{proof}
It remains to examine a combination \(y=\sum_j c_j y_j\) with
a nonzero coefficient in a growing group. Choose the group with
largest real part among the nonzero coefficients, and use
\(s=\int_{X_1}^x \mu(u)\dd u\) as independent variable. In the
chosen group let \(g(s)\) be the common real part of \(\Phi_j\).
It satisfies \(g(s)\ge c s-C\) with \(c>0\). Terms from lower
groups are exponentially small relative to \(e^{g(s)}\).

Let \(x=x(s)\) be the inverse change of variable. Uniformly for
\(0\le u\le1\),
\[
 \Phi_j(x(s+u))-\Phi_j(x(s))
        =\varepsilon_j u+o(1)\qquad (s\to\infty).
\]
This follows from \(\rho_j(\zeta(x))\to\varepsilon_j\). By
\eqref{eq:fundamental}, the function
\[
 \frac{ y(x(s+u))}{q(x(s+u))^{-p/2} e^{g(s)}}
\]
is the sum of \(c_j e^{i\operatorname{Im}\Phi_j(x(s))}
e^{\varepsilon_j u}\) over the chosen group plus a uniform
\(o(1)\) on \(0\le u\le1\). The fixed functions \(e^{\varepsilon_j u}\)
are linearly independent on \([0,1]\). Their Gram matrix gives
a lower bound on the \(L_2(0,1)\)-norm of the sum in terms of
\(\sum |c_j|^2\), uniformly in \(s\). In the new variable
\(q^{-p}\dd x=q^{-1}\dd s\). The derivative bound in \emph{(Q)}
gives \(q(x)\le C(1+x)^M\) for some \(M\), and \(x(s)\le C(1+s)\).
The integral of \(|y|^2\) over the part \(s\le\int_{X_1}^x \mu\le s+1\)
is therefore bounded below by \(c' e^{2cs}(1+s)^{-M}\) for all
large \(s\). This proves \(y\notin L_2\).
\end{proof}

The endpoint zero is regular and every solution is square integrable
on compact intervals near zero. Lemma \ref{lem:l2dimension} at
\(\lambda=i,-i\) therefore gives the defect indices
\((n+1,n+1)\). The same count holds for the minimal operator
on every tail \((X,\infty)\).

For \(y,v\in\Dmax\) the Lagrange bracket is
\begin{equation}\label{eq:bracket}
 [y,v](x)=(-1)^n\sum_{j=0}^{m-1}(-1)^j
             y^{(m-1-j)}(x)\overline{v^{(j)}(x)} .
\end{equation}
The Green identity is
\[
 \langle L_0^*y,v\rangle-\langle y,L_0^*v\rangle
       =[y,v](\infty)-[y,v](0).
\]
The bracket at infinity exists because its derivative
\((\ell y)\bar v-y\overline{\ell v}\) is integrable. The
quotient \(\Dmax/\Dmin\) has complex dimension \(2(n+1)\)
by the extension theory for closed symmetric operators
\cite{Naimark,BirmanSolomyak}. Cutoffs of polynomials realize all jets
at zero using support near zero. Their classes span a nondegenerate
boundary subspace of dimension \(2n\), orthogonal for the Green form
to classes with all jets zero at zero. On this complement the Green
form is the bracket at infinity. Its nondegenerate quotient has
dimension two.

To obtain reference functions for this quotient, at \(\lambda=0\)
choose the solution \(y_1\) corresponding to \(\varepsilon_1=i\).
By \eqref{eq:fundamental}, its bracket with itself at infinity is
\begin{equation}\label{eq:bracket-normal}
 [y_1,y_1](\infty)
    =(-1)^n\sum_{j=0}^{m-1}(-1)^j i^{m-1-j}(-i)^j=-mi .
\end{equation}
The exponential factors cancel because the phase is purely
imaginary. Take the real and imaginary parts of \(y_1\) and
multiply by a real smooth cutoff equal to one on the tail and
zero near the origin. Divide the second function by \(n\).
The resulting real functions \(v_1,v_2\) are in \(\Dmax\) and
satisfy \([v_1,v_2](\infty)=1\).

For \(0\le\vartheta<\pi\) an explicit separated domain is
\begin{equation}\label{eq:domain}
 D(L_\vartheta)=
 \left\{y\in\Dmax:
 \begin{array}{l}
  y^{(j)}(0)=0,\quad 0\le j<n,\\[2pt]
  \cos\vartheta\,[y,v_1](\infty)+
  \sin\vartheta\,[y,v_2](\infty)=0
 \end{array}\right\}.
\end{equation}
The conditions at zero leave an isotropic subspace of dimension
\(n\), and the real linear combination of brackets specifies a
one-dimensional isotropic subspace at infinity. Their direct sum
is maximal isotropic in \(\Dmax/\Dmin\). The Green identity thus
gives a self-adjoint restriction of \(L_0^*\) for every
\(\vartheta\). This construction also applies with \(X\) in place
of zero.

\section{A Green kernel and its spectral properties}

We use the fundamental system at \(\lambda=i\). In this section
write \(y_j(x)=y_j(x,i)\), and let \(\mathcal Y(x)\) be the
matrix with columns \(Y_j(x,i)\). We
let \(f_j^*(x)\) denote the \(j\)-th component of
\(\sigma\mathcal Y(x)^{-1}e_m\), where \(e_m\) is the last coordinate
vector. With the enumeration \eqref{eq:root-order}, define the kernel
\begin{equation}\label{eq:kernel}
 K(x,\eta,i)=
 \begin{cases}
  \displaystyle\sum_{j=1}^n y_j(x) f_j^*(\eta),& x>\eta,\\
  \displaystyle-\sum_{j=n+1}^{2n}y_j(x) f_j^*(\eta),& x<\eta .
 \end{cases}
\end{equation}
Set \(w(x)=q(x)^{-p/2}\) on \(x\ge X_1\) and extend \(w\) by
\(1\) on \([0,X_1)\). Formula \eqref{eq:fundamental} gives
\begin{equation}\label{eq:kernel-bounds}
 |y_j(x)|\le C w(x)e^{\operatorname{Re}\Phi_j(x)},\qquad
 |f_j^*(x)|\le C w(x)e^{-\operatorname{Re}\Phi_j(x)}.
\end{equation}
For the second bound we use the inverse of
\[
 \mathcal Y(x)=\mu(x)^{-(m-1)/2}D(\mu(x))
       (T_0+o(1))\diag(e^{\Phi_j(x)}).
\]
The last coordinate of \(D(\mu)^{-1}e_m\) is \(\mu^{-(m-1)}\),
so the inverse envelope in \eqref{eq:kernel-bounds}
is again \(\mu^{-(m-1)/2}\). The estimates extend to the
initial compact interval by taking \(\Phi_j=0\) there and increasing
\(C\). The monotonicity of the real parts of the phases gives
\begin{equation}\label{eq:green-majorant}
 |K(x,\eta,i)|\le C w(x)w(\eta)\qquad (x,\eta\ge0,\ x\ne\eta).
\end{equation}
Indeed the exponential product is bounded in the direction
of the appropriate triangle in \eqref{eq:kernel}.

Let \(K_X\) be the operator with kernel \eqref{eq:kernel} on
\((X,\infty)\). It is Hilbert--Schmidt by
\eqref{eq:green-majorant}. Variation of constants gives
\((\ell-i)K_X f=f\) for \(f\in L_2(X,\infty)\).
In the formula for \(K_X f\) the integrals for \(1\le j\le n\)
run from \(X\) to \(x\), and those for \(n+1\le j\le 2n\)
run from infinity to \(x\). The latter converge by
Cauchy--Schwarz and \eqref{eq:kernel-bounds}. The resulting vector
of derivatives is locally absolutely continuous and solves the
inhomogeneous first-order system. By the Hilbert--Schmidt bound,
its scalar component is in \(L_2\) and belongs to the maximal
domain. Hence
\begin{equation}\label{eq:res-rank}
 \rank\bigl((L_{X,\infty}-i)^{-1}-K_X\bigr)\le m .
\end{equation}
The range of the difference lies in the square-integrable
homogeneous solutions. In particular every such resolvent is
compact, including at \(X=0\).

\begin{proof}[Proof of the bound \eqref{eq:tail-count}]
Put \(M_X=\int_X^\infty w(t)^2\dd t\) and partition
\((X,\infty)\) into \(J_0\) intervals of equal mass \(M_X/J_0\)
for the measure \(w^2(t)\dd t\).
Restrict the kernel \(K_X\) to pairs of points in different
intervals. On each row interval its range lies in the span
of \(y_1,\ldots,y_m\) restricted to that interval, because
the order of \(x\) and \(t\) is fixed on each off-diagonal rectangle.
The resulting operator therefore has rank at most \(mJ_0\).
The diagonal rectangles define a direct sum of operators whose
Hilbert--Schmidt norms are at most \(CM_X/J_0\) by
\eqref{eq:green-majorant}. Its operator norm has the same bound.
Using \eqref{eq:res-rank} and the approximation characterization of
singular values yields
\[
 s_{mJ_0+m+1}\bigl((L_{X,\infty}-i)^{-1}\bigr)
                  \le CM_X/J_0 .
\]
The singular values of this resolvent are the numbers
\((1+\lambda^2)^{-1/2}\) with multiplicity.
Take \(J_0=\lfloor CM_X(1+R^2)^{1/2}\rfloor+1\) to obtain
\(\Ncal_{L_{X,\infty}}([-R,R])\le mJ_0+m\). This implies
\eqref{eq:tail-count}.
\end{proof}

\begin{lemma}\label{lem:rank-count}
Let \(L\) and \(\widetilde L\) be self-adjoint operators with compact resolvent.
Suppose \(\rank((L-a)^{-1}-(\widetilde L-a)^{-1})\le r_0\) at a
common real resolvent point \(a\) below a bounded interval \(I\).
Then
\begin{equation}\label{eq:rank-count}
 |\Ncal_L(I)-\Ncal_{\widetilde L}(I)|\le 2r_0 .
\end{equation}
\end{lemma}

\begin{proof}
The map \(\lambda\mapsto(\lambda-a)^{-1}\) sends \(I\) to an
interval in \((0,\infty)\) bounded away from zero. The number of
eigenvalues of a compact self-adjoint operator in such an interval
is a difference of two threshold counts, with strict or non-strict
inequalities according to the endpoints. Each positive threshold
count changes by at most \(r_0\) under a perturbation of rank
\(r_0\). This follows by intersecting the corresponding positive
spectral subspace with the kernel of the perturbation and using
the variational principle. Applying the estimate at both thresholds
proves \eqref{eq:rank-count}.
\end{proof}

For two extensions of the same minimal operator the resolvent
difference has rank at most \(m\) at every common resolvent point,
by the same homogeneous-equation argument as in
\eqref{eq:res-rank}. A common real resolvent point below any
bounded interval exists because both spectra are discrete.
This proves the last assertion of Theorem \ref{th:tail}.

We also use the interval splitting at \(X>0\). Let \(L_{0,X}\)
be the realization on \((0,X)\) with \(y^{(j)}=0\) at both endpoints
for \(0\le j<n\). The operator \(L_{0,X}\) has compact resolvent
by the corresponding closed form on \(H_0^n(0,X)\). For
a common resolvent point of \(L\) and
\(L_{0,X}\oplus L_{X,\infty}\), the range of their resolvent difference
consists of homogeneous solutions separately on the two intervals.
Its dimension is at most \(2m\), uniformly in \(X\). Lemma
\ref{lem:rank-count} gives
\begin{equation}\label{eq:split}
 \bigl|\Ncal_L(I)-\Ncal_{L_{0,X}}(I)-\Ncal_{L_{X,\infty}}(I)\bigr|
 \le 4m
\end{equation}
for every bounded interval \(I\), with the same constant for
all \(X\).

\section{Asymptotic formulas for the eigenvalue distribution function}

\subsection{Estimates on a finite interval}

Let
\[
 H(Y)=\int_0^Y h(x)\dd x .
\]
\begin{lemma}\label{lem:primitive}
Under \emph{(Q)} and \emph{(H)}, \(H(Y)=o(q(Y)^p)\) as \(Y\to\infty\).
\end{lemma}

\begin{proof}
There exists a bounded periodic primitive \(S_1\) of \(S\).
With \(c=b\chi\), integration by parts on the tail gives
\[
 \int_{x_0}^Y h(x)\dd x
    =c(x)q(x)^pS_1(\varphi(x))\Big|_{x_0}^Y
        -\int_{x_0}^Y
          \bigl(c'(x)q(x)^p+c(x)(q(x)^p)'\bigr)
             S_1(\varphi(x))\dd x .
\]
Here \(q b/\varphi'=c q^p\), \(c(x)\to0\), and \(c'\in L_1\).
For \(Y\ge T_0\ge x_0\) use the monotonicity of \(q^p\) to
bound the integrals on \([T_0,Y]\), divided by \(q(Y)^p\), by
\[
 \|S_1\|_\infty\left(\int_{T_0}^\infty |c'(x)|\dd x
                    +\sup_{x\ge T_0}|c(x)|\right).
\]
The finite initial contribution goes to zero after division by
\(q(Y)^p\), as does the boundary term at \(Y\).
Letting \(T_0\to\infty\) proves the claim.
\end{proof}

Fix \(l_0>0\) and put \(X=l_0 a_R\), where \(a_R\) is given by
\eqref{eq:scale}. Use the unitary change of variable \(x=a_R t\)
on \((0,X)\) and divide the operator by \(R\).
Write \(\epsilon_R=W(R)^{-1}\), \(q_R(t)=q(a_Rt)/R\), and
\(h_R(t)=h(a_Rt)/R\).
The resulting form of \(L_{0,X}/R\) on \(H_0^n(0,l_0)\) is
\begin{equation}\label{eq:finite-form}
 \epsilon_R^{2n}\|u^{(n)}\|_2^2
       -\int_0^{l_0} q_R(t)|u(t)|^2\dd t
       -\int_0^{l_0} h_R(t)|u(t)|^2\dd t .
\end{equation}
By regular variation \(q_R(t)\to t^\alpha\) uniformly on \([0,l_0]\).
On compact subintervals of \((0,l_0]\), this follows from monotonicity,
pointwise convergence and continuity of the limit. Near \(0\) use
boundedness on the initial compact interval and then monotonicity
to bound \(q_R\) by its value at a small fixed positive \(t\).
Lemma \ref{lem:primitive} and monotonicity give
\begin{equation}\label{eq:primitive-scaled}
 \sup_{0\le t\le l_0}\left|\int_0^t h_R(s)\dd s\right|
   =\frac{\sup_{0\le Y\le l_0 a_R}|H(Y)|}{R a_R}
   =o(\epsilon_R).
\end{equation}
Indeed, for \(Y\) sufficiently large \(H(Y)\) is bounded in
modulus by an arbitrarily small multiple of \(q(Y)^p\),
and \(q(l_0 a_R)/R\to l_0^\alpha\).

By the vanishing trace of \(u\), integration by parts and
\eqref{eq:primitive-scaled} give
\[
 \left|\int_0^{l_0} h_R|u|^2\dd t\right|
       \le 2o(\epsilon_R)\|u'\|_2\|u\|_2 .
\]
Interpolation for the zero extension of \(u\) to the line gives
\(\|u'\|_2\le\|u^{(n)}\|_2^{1/n}\|u\|_2^{1-1/n}\).
Using Young's inequality yields a sequence \(\eta_R\to0\) such that
\begin{equation}\label{eq:form-small}
 \left|\int_0^{l_0} h_R|u|^2\dd t\right|
       \le \eta_R\bigl(\epsilon_R^{2n}\|u^{(n)}\|_2^2
                         +\|u\|_2^2\bigr).
\end{equation}

\begin{lemma}\label{lem:finite-weyl}
For \(X=l_0 a_R\) and every fixed \(s\in\R\),
\begin{equation}\label{eq:finite-weyl}
 \frac{\Ncal_{L_{0,X}}((-\infty,Rs])}{W(R)}
       \longrightarrow \frac1\pi
               \int_0^{l_0}(t^\alpha+s)_+^\kappa\dd t .
\end{equation}
The same limit holds with a strict upper endpoint.
\end{lemma}

\begin{proof}
By \eqref{eq:form-small} and uniform convergence of \(q_R\),
the form \eqref{eq:finite-form} lies between forms with kinetic
coefficients \((1\pm\tilde\eta_R)\epsilon_R^{2n}\) and
multiplication terms \(-t^\alpha\pm\tilde\eta_R\), where
\(\tilde\eta_R\to0\). Apply the minimum--maximum principle to
these bounding forms. On a fixed partition of \([0,l_0]\),
bound \(t^\alpha\) on each cell by its minimum and its maximum.
The form domains \(\bigoplus H_0^n\) and \(\bigoplus H^n\) on
the cells respectively restrict and enlarge \(H_0^n(0,l_0)\).
These inclusions give upper and lower spectral thresholds and
hence lower and upper counting bounds.

On a cell of length \(l\) with constant background \(c\),
use the periodic domain \(H^n_{\mathrm{per}}\). Its eigenvalues
for the form are
\[
 (1\pm\tilde\eta_R)\epsilon_R^{2n}(2\pi j/l)^{2n}
                   -c\pm\tilde\eta_R,\qquad j\in\mathbb Z .
\]
After multiplication by \(\epsilon_R\), the count up to \(s\)
tends to \(l(c+s)_+^\kappa/\pi\). This follows by counting the
integers with absolute value bounded by the scaled momentum.
The periodic domain has codimension \(n\) in \(H^n\), and
contains \(H_0^n\) with codimension \(n\). The variational
principle thus changes each cell count by at most \(n\)
when passing from the periodic domain to either of the domains
used for bracketing. Summation over the fixed partition gives
lower and upper Riemann sums for the integral in
\eqref{eq:finite-weyl}. Refining the partition proves the formula.
The integral is continuous in \(s\), so bounding the strict
count between non-strict counts at \(s-\sigma_0\) and \(s\)
and letting \(\sigma_0\downarrow0\) gives the final assertion.
\end{proof}

\subsection{Removal of the cutoff}

By the change of variable \(x=Xt\) and dominated convergence,
using \eqref{eq:power-lower},
\begin{equation}\label{eq:weight-tail}
 \frac{\int_X^\infty q(x)^{-p}\dd x}{Xq(X)^{-p}}
     \longrightarrow \int_1^\infty t^{-\alpha p}\dd t
       =\frac1{\alpha p-1}.
\end{equation}
In particular for \(X=l_0 a_R\),
\begin{equation}\label{eq:tail-scale}
 \limsup_{R\to\infty}
 \frac{\Ncal_{L_{X,\infty}}([-R,R])}{W(R)}
 \le C\frac{l_0^{1-\alpha p}}{\alpha p-1},
\end{equation}
by Theorem \ref{th:tail}, since
\(q(l_0 a_R)/R\to l_0^\alpha\). The right-hand side tends to zero
as \(l_0\to\infty\).

Take differences in \eqref{eq:finite-weyl} at \(s=1,0\)
for the positive window, and \(s=0,-1\) with the appropriate
endpoint convention for the negative window. For fixed \(l_0\)
this gives the integrals in \eqref{eq:constants} truncated
to \([0,l_0]\). Formula \eqref{eq:split} and
\eqref{eq:tail-scale} bound the limiting error on passing to
the whole half-line by \(C l_0^{1-\alpha p}\).
Sending \(l_0\to\infty\) proves \eqref{eq:weyl}.

Finally, put \(\lambda=R\) and \(\lambda=-R\) in the integral
defining \(\delta(\lambda)\), change variables \(x=a_R t\), and
divide by \(W(R)\). The resulting integrands for
\(\delta(R)/W(R)\) and \(-\delta(-R)/W(R)\) converge uniformly on
compact \(t\)-intervals to those in \eqref{eq:constants}.
For all sufficiently large \(t\)
the quantity \(q_R(t)\) is at least \(2\), uniformly for large \(R\)
by \eqref{eq:power-lower}. The mean value theorem bounds each
scaled integrand there by \(C q_R(t)^{-p}\).
The right-hand side is bounded by an integrable power of \(t\) by
\eqref{eq:power-lower}. Thus \(\delta(R)/W(R)\to C_+\) and
\(-\delta(-R)/W(R)\to C_-\). Combining these limits with
\eqref{eq:N} and \eqref{eq:weyl} proves \eqref{eq:phase-integrals}
and completes the proof of Theorem \ref{th:main}.

\section{Constants, examples, and consequences}

\subsection{Evaluation of the constants}

Let \(B(a,b)\) be the beta function. For \(d\) as in
\eqref{eq:scale}, one has
\begin{equation}\label{eq:beta}
 C_+=\frac{\kappa}{\pi\alpha d}B\!\left(\frac1\alpha,1-d\right),
 \qquad
 C_-=\frac{\kappa}{\pi\alpha d}B(\kappa,1-d).
\end{equation}
Indeed, the integrals in \eqref{eq:constants} with \(1\) replaced
by \(s>0\) scale as \(s^d\). By integrating first in \(s\),
their derivatives at \(s=1\), omitting the factor \(1/\pi\),
are respectively
\[
 \kappa\int_0^\infty (t^\alpha+1)^{-p}\dd t,\qquad
 \kappa\int_1^\infty (t^\alpha-1)^{-p}\dd t .
\]
This follows from the fundamental theorem of calculus and
Tonelli's theorem applied to the nonnegative integrands in the
energy variable. The second derivative involves a locally
integrable singularity at \(t=1\) because \(p<1\). Substituting
\(u=t^\alpha\) in the first integral and \(u=t^\alpha-1\)
in the second gives \eqref{eq:beta}. Euler's reflection formula
then yields
\begin{equation}\label{eq:ratio}
 \frac{C_-}{C_+}=\frac{\sin(\pi/\alpha)}{\sin(\pi\kappa)}.
\end{equation}

\subsection{Power and logarithmic models}

Suppose \(q(x)=x^\alpha\) and \(\varphi(x)=x^\beta\) on a tail.
Then \(\chi(x)=x^{1+\alpha\kappa-\beta}/\beta\) and the phase
hypothesis holds whenever
\begin{equation}\label{eq:power-threshold}
 \beta>1+\frac{\alpha}{2n}.
\end{equation}
Here \(W(R)=R^d\). Numbering the positive eigenvalues increasingly
and the negative ones by increasing absolute value, we obtain
\[
 \lambda_j^+\sim (j/C_+)^{1/d},\qquad
 \lambda_j^-\sim -(j/C_-)^{1/d}\qquad (j\to\infty).
\]
For \(n=1\) and \(\alpha=4\), the exponent \(d\) is \(3/4\) and
\(C_-/C_+=1/\sqrt{2}\).
For \(n=2\) and \(\alpha=2\), the exponent is also \(3/4\),
and \(C_-/C_+=\sqrt{2}\).

Let now \(q(x)=x^\alpha(\log x)^\rho\) on a tail and put
\[
 \varphi(x)=x^{1+\alpha\kappa}(\log x)^\gamma,\qquad
 \gamma>\rho\kappa .
\]
The ratio \(\chi\) tends to zero and is eventually decreasing,
as can be checked by differentiation. This phase satisfies
\emph{(H)} even though the power of \(x\) in the phase is exactly
\(1+\alpha\kappa\). The asymptotic inverse of \(q\) is
\[
 a_R\sim \alpha^{\rho/\alpha}
                R^{1/\alpha}(\log R)^{-\rho/\alpha},
\]
as follows by substituting the right-hand side into \(q\) and
using monotonicity and regular variation. Hence the counting scale
is \(W(R)\sim \alpha^{\rho/\alpha}R^d(\log R)^{-\rho/\alpha}\),
with the same constants \eqref{eq:beta}. This example includes
\(q=x^\alpha\) with a logarithmic acceleration of the critical
power phase.

\subsection{Schatten classes of the resolvent}

\begin{corollary}\label{cor:schatten}
Under the hypotheses of Theorem \ref{th:main}, for every self-adjoint
extension \(L\), \(\lambda\in\C\setminus\R\), and \(s>0\),
\[
 (L-\lambda)^{-1}\in\Schatten_s
 \quad\Longleftrightarrow\quad
 s>\kappa\ \text{ and }\ \int_{x_0}^\infty q(x)^{\kappa-s}\dd x<\infty .
\]
In particular the resolvent is trace class. It belongs to
\(\Schatten_s\) for \(s>d\), and at \(s=d\) the criterion is the
integrability of \(q^{-1/\alpha}\).
\end{corollary}

\begin{proof}
The total absolute-value count is asymptotic to
\((C_++C_-)R^\kappa a_R\). For any fixed nonreal \(\lambda\), the
summability of \(|\lambda_j-\lambda|^{-s}\) away from a finite spectral
window is equivalent to that of \(|\lambda_j|^{-s}\).
Integration of the counting function shows that the latter
condition is equivalent to
\(\int^\infty R^{\kappa-s-1}a_R\dd R<\infty\).
This integral diverges for \(s\le\kappa\).
For \(s>\kappa\), express \(a_R\) as \(x_0\) plus the length of
\(\{x>x_0:q(x)<R\}\). Interchanging the order of integration
gives the claimed criterion. Since \(\alpha p>1\), it holds at
\(s=1\) by \eqref{eq:power-lower}, and it holds at all \(s>d\)
by the same estimate with a sufficiently small \(\epsilon\).
At \(s=d\), \(\kappa-s=-1/\alpha\).
\end{proof}

For the logarithmic model the resolvent belongs to the critical
class \(\Schatten_d\) exactly when \(\rho>\alpha\). This follows
by integrating \(q^{-1/\alpha}=x^{-1}(\log x)^{-\rho/\alpha}\)
on a tail.

\subsection{Changes on a compact interval}

\begin{corollary}\label{cor:compact-changes}
Suppose two expressions of the form \eqref{eq:expression} agree
beyond a finite \(X\) and satisfy the hypotheses of
Theorem \ref{th:main}. For any two of their self-adjoint
realizations \(L^{(1)},L^{(2)}\), the difference
\(\Ncal_{L^{(1)}}(I)-\Ncal_{L^{(2)}}(I)\) stays bounded over all bounded
intervals \(I\).
\end{corollary}

\begin{proof}
Split the half-line at \(X\) and choose a common tail realization.
By \eqref{eq:split}, it suffices to compare the two regular
realizations \(B_1,B_2\) on \((0,X)\) with the same conditions
at both endpoints. Their multiplication operators are bounded.
The variational principle compares each list of eigenvalues with
that of the zero-potential problem by a uniform additive shift in
energy. For the zero-potential problem the number of levels in an
interval of fixed length is uniformly bounded over the location of
the interval. This follows by comparing its form domain with the
periodic domain, of which it is a subspace of codimension \(n\),
and using the periodic eigenvalues \((2\pi j/X)^{2n}\).
The comparison on each endpoint of \(I\) gives the asserted bound.
\end{proof}


\begin{thebibliography}{99}

\bibitem{BinghamGoldieTeugels}
N.~H. Bingham, C.~M. Goldie, and J.~L. Teugels,
\emph{Regular Variation},
Encyclopedia of Mathematics and its Applications, vol.~27,
Cambridge University Press, Cambridge, 1987.
\href{https://doi.org/10.1017/CBO9780511721434}{doi:10.1017/CBO9780511721434}.

\bibitem{BirmanSolomyak}
M.~Sh. Birman and M.~Z. Solomyak,
\emph{Spectral Theory of Self-Adjoint Operators in Hilbert Space},
D. Reidel Publishing Company, Dordrecht, 1987.
\href{https://doi.org/10.1007/978-94-009-4586-9}{doi:10.1007/978-94-009-4586-9}.

\bibitem{CoddingtonLevinson}
E.~A. Coddington and N. Levinson,
\emph{Theory of Ordinary Differential Equations},
McGraw-Hill, New York, 1955.

\bibitem{KhusnullinSultanaevValeev}
I.~Kh. Khusnullin, Y.~T. Sultanaev, and N.~F. Valeev,
Distribution of eigenvalues of an even-order differential operator
with oscillating coefficients,
\emph{Proc. Inst. Math. Mech. Natl. Acad. Sci. Azerbaijan}
\textbf{52} (2026), no.~1, 3--17.
\href{https://doi.org/10.30546/2409-4994.2026.52.1.0317}
     {doi:10.30546/2409-4994.2026.52.1.0317}.

\bibitem{KostyuchenkoSargsyan}
A.~G. Kostyuchenko and I.~S. Sargsyan,
\emph{Distribution of Eigenvalues. Self-Adjoint Ordinary
Differential Operators},
Nauka, Moscow, 1979 (Russian).

\bibitem{MurtazinSultanaev}
Kh.~Kh. Murtazin and Ya.~T. Sultanaev,
Formulas for the distribution of eigenvalues of nonsemibounded
Sturm--Liouville operators,
\emph{Math. Notes} \textbf{28} (1980), no.~4, 733--737.
\href{https://doi.org/10.1007/BF01140132}{doi:10.1007/BF01140132}.

\bibitem{Naimark}
M.~A. Naimark,
\emph{Linear Differential Operators. Part II. Linear Differential
Operators in Hilbert Space},
Frederick Ungar Publishing Co., New York, 1968.

\bibitem{ValeevNazirovaSultanaev}
N.~F. Valeev, E.~A. Nazirova, and Ya.~T. Sultanayev,
On a new approach for studying asymptotic behavior of solutions to
singular differential equations,
\emph{Ufa Math. J.} \textbf{7} (2015), no.~3, 9--14.
\href{https://doi.org/10.13108/2015-7-3-9}{doi:10.13108/2015-7-3-9}.

\bibitem{ValeevMyakinovaSultanaev}
N.~F. Valeev, O.~V. Myakinova, and Ya.~T. Sultanaev,
On the asymptotics of solutions of a singular \(n\)th-order
differential equation with nonregular coefficients,
\emph{Math. Notes} \textbf{104} (2018), no.~4, 606--611.
\href{https://doi.org/10.1134/S0001434618090262}{doi:10.1134/S0001434618090262}.

\end{thebibliography}
\end{document}